\documentclass[trackchanges]{aastex701}

\usepackage{amsmath}
\usepackage{siunitx}
\defcitealias{mandal19}{HM19}
\defcitealias{mandal2020}{MH20}
\defcitealias{mandal21}{MHG21}
\defcitealias{mandal24_IW}{MH24}

\begin{document}

\title{Observational Evidence for Magnetohydrodynamic Rossby Waves in the Sun}
\author[orcid=0000-0003-3067-288X,sname='Mandal']{Krishnendu Mandal}
  \affiliation{New Jersey Institute of Technology, Newark, NJ 07102, USA}
  \email[show]{krishnendu.mandal@njit.edu} 
  \correspondingauthor{Krishnendu Mandal}

\author[orcid=0000-0003-0364-4883,sname='Kosovichev']{Alexander G. Kosovichev}
  \affiliation{New Jersey Institute of Technology, Newark, NJ 07102, USA}
  \affiliation{NASA Ames Research Center, Moffett Field, CA 94035, USA}
  \email{alexander.g.kosovichev@njit.edu}

\begin{abstract}
 Magnetic Rossby (MHD Rossby) waves have long been proposed as a mechanism for modulating solar magnetic activity and explaining intermediate-term periodicities, such as the Rieger-type periodicities. Unlike their hydrodynamic counterparts, MHD Rossby waves possess two dispersion branches: a fast retrograde branch that approaches the hydrodynamic Rossby-wave solution in the weak-field limit and is progressively modified by magnetic effects at higher azimuthal orders, and a slow prograde branch of purely magnetic origin whose frequency increases rapidly with azimuthal order. Here, we report observational signatures of both theoretical branches using 15 years of line-of-sight Doppler velocity observations from the Helioseismic and Magnetic Imager (HMI) aboard the Solar Dynamics Observatory (SDO). We detect MHD Rossby waves in the near-surface shear layer. Their measured dispersion relations broadly agree with shallow-water MHD Rossby-wave theory, and the inferred Alfv\'{e}n speeds correspond to magnetic-field strengths of $\sim$60--270~G at $0.98\,R_\odot$. These observations have broad implications for understanding the interaction between magnetic fields and global-scale inertial waves in the solar interior, with important consequences for magnetic-flux emergence, solar-cycle variability, and solar dynamo theory.
\end{abstract}

               
\section{Introduction}
Recent helioseismic observations have revealed several types of inertial waves in the Sun. Among these, the first to be observed were the equatorial Rossby waves \citep[][]{gizon18,mandal19,mandal21}. These large-scale waves arise from the latitudinal variation of the Coriolis parameter \citep[][]{provost_81,saio_82}. A theoretical description of their origin, based on the balance between the Coriolis and pressure-gradient forces, was presented by \citet{dikpati_2020_MR} \citep[also see][]{bekki22_linear,jishnu22,hindman_23,blume23,jain_2024,gustavo_2026_polar}. They further showed that the Lorentz force associated with the solar magnetic field can modify the propagation of Rossby waves, giving rise to magnetohydrodynamic (MHD) effects. Previous observational studies have largely interpreted the detected equatorial Rossby waves as purely hydrodynamic modes. However, the Sun possesses a large-scale magnetic field that undergoes cyclic variations over the 11-year solar cycle. Consequently, magnetic fields are expected to play an important role in the dynamics of these global-scale waves.
To investigate the influence of magnetic fields on Rossby waves, the MHD shallow-water equations provide a useful theoretical framework \citep[][]{gilman_2000,schecter_2001}. Using this framework, \citet{zaqa07} derived the dispersion relation for Rossby waves in the presence of a toroidal magnetic field. Analytical expressions for these dispersion relations can be obtained for simple magnetic field configurations, such as a toroidal field of the form $B = B_0 \sin\theta$, where $\theta$ is the colatitude. Under the adopted magnetic-field approximation, the dispersion relation for MHD Rossby waves can be obtained by solving the quadratic algebraic equation (Equation 44) of \citet{zaqa07}, yielding two branches:

\begin{align}
     \frac{\sigma_{+}}{m}=-\frac{\Omega}{\ell(\ell+1)}+ \sqrt{\frac{\Omega^2}{\ell^2(\ell+1)^2}+\frac{V_A^2}{r^2}\frac{\ell(\ell+1)-2}{\ell(\ell+1)}},\label{eq:sigma_p}\\
     \frac{\sigma_{-}}{m}=-\frac{\Omega}{\ell(\ell+1)}- \sqrt{\frac{\Omega^2}{\ell^2(\ell+1)^2}+\frac{V_A^2}{r^2}\frac{\ell(\ell+1)-2}{\ell(\ell+1)}},\label{eq:sigma_n}
\end{align}

Here, $\Omega/2\pi$ is the solar rotation frequency, which we take to be 453.1 nHz; $r$ is the radius; $\ell$ and $m$ are the spherical harmonic degree and azimuthal order, respectively; and $V_A=B_0/\sqrt{4\pi\rho}$ is the Alfv\'{e}n speed, where $B_0$ and $\rho$ denote the magnetic-field strength and density at radius $r$, respectively. In the absence of a magnetic field, the dispersion relation reduces to that of purely hydrodynamic Rossby waves:
\begin{equation}
\frac{\sigma}{m}=-\frac{2\Omega}{\ell(\ell+1)}.
\label{eq:disp_HD}
\end{equation}

A finite magnetic field modifies this hydrodynamic dispersion relation, giving rise to two distinct branches of MHD Rossby waves. The $\sigma_{-}$ branch, described by Equation~\ref{eq:sigma_n}, corresponds to the fast retrograde magneto-Rossby wave, which continuously approaches the hydrodynamic Rossby mode as the magnetic-field strength decreases to zero. The $\sigma_{+}$ branch, described by Equation~\ref{eq:sigma_p}, represents the slow prograde magneto-Rossby wave, which has no finite-frequency hydrodynamic counterpart. In the limit $B_0\rightarrow 0$, Equation~\ref{eq:sigma_n} recovers the hydrodynamic dispersion relation given by Equation~\ref{eq:disp_HD}, whereas $\sigma_{+}$ approaches zero. Thus, the magnetic field introduces a distinct slow prograde branch while modifying the frequency of the fast retrograde branch.

Magneto-Rossby waves have long been proposed as a possible mechanism underlying the so-called solar seasons, namely quasi-periodic variations in solar activity on timescales distinct from the 11-year solar cycle. Such periodicities have been reported over a wide range of timescales, from a few months to several centuries. \citet{gleissberg_1939} found a long-term periodicity of approximately seven to eight solar cycles in sunspot-number amplitudes over the period from 1750 to 1928. At the shorter end, it includes the 154-day Rieger periodicity \citep[][]{rieger_1984}. \citet{rieger_1984} first reported a periodicity of 154 days in $\gamma$-ray flare activity during the interval from February 1980 to August 1983. Similar periodicities have subsequently been identified in a wide range of solar activity indices \citep{bai_1987,lean_1990,oliver_1998}. A comprehensive review of solar-cycle variability is provided by \citet{hathaway_2010_review}. Although considerable effort has been devoted to understanding both the short- and long-term variability of solar activity, the physical mechanisms responsible for these variations remain an active area of research. It is widely believed that the solar dynamo operates near the tachocline, based on both theoretical studies \citep{dikpati_2001,browning_2006,guerrero_2016_tacho} and recent observational evidence suggesting that the dynamo is deep-seated, possibly originating near the tachocline or throughout the convection zone \citep{kosovichev2019,mandal26}. If MHD Rossby waves are present in the tachocline region, they can interact with the dynamo-generated magnetic field. The pressure perturbations associated with these waves, producing alternating regions of depressions and bulges, may facilitate the buoyant rise of magnetic flux. As a result, MHD Rossby waves could periodically enhance magnetic flux emergence, providing a possible explanation for the quasi-periodic bursts of solar activity \citep{zaqa_QBO_2010,gurgenashvili_2016,dikpati2018}. Even Maunder-like solar minima can be explained using MHD Rossby waves \citep{zaqa_2015,raphaldini_2020}. Although both short- and long-term periodicities may be explained by the characteristic periods of MHD Rossby waves, alternative mechanisms to explain long-term periodicities of the solar cycle have also been proposed. In particular, random fluctuations in the dynamo parameters can reproduce the long-term variability of solar activity \citep{choudhuri_2012}. For reviews on theoretical explanations of long-term solar-cycle variability, see \citet{karak_2023}. Given the potential importance of MHD Rossby waves in solar dynamics, it is crucial to establish their existence observationally. A recent mode-coupling analysis reported a possible detection of these modes \citep{hanasoge_2026_MR}, but a result of this significance
requires independent confirmation.

\section{Data Analysis}\label{sec:data}
Flows in the solar interior perturb the eigenfunctions of an otherwise spherically symmetric solar model, causing the perturbed eigenfunctions to become linear combinations of the unperturbed normal modes. The eigenfunctions computed from Model S \citep{jcd_1996_modelS}, a spherically symmetric reference model of the Sun, form a complete and orthogonal basis. Consequently, the perturbed eigenfunctions, $\boldsymbol{\xi}_{k}$, can be expressed as
$\boldsymbol{\xi}_{k}=\sum_{k'} c_{kk'}\,\boldsymbol{\xi}_{k'}^{0}$
where $\boldsymbol{\xi}_{k'}^{0}$ are the unperturbed eigenfunctions, $k$ and $k'$ denote the p-mode quantum numbers (angular degree and azimuthal and radial orders), and $c_{kk'}$ are the mode-coupling coefficients that characterize the perturbations. 

In this work, we employ the helioseismic normal-mode coupling technique \citep{woodard_14,woodard16,hanasoge17_etal} to quantify the influence of solar interior flows by measuring the mode-coupling coefficients. Our analysis is based on spherical-harmonic time series, $\Phi_{\ell, m}$, obtained by applying a spherical-harmonic transform to the line-of-sight Doppler velocity observations, where $\ell$ and $m$ denote the harmonic degree and azimuthal order, respectively. These time series are publicly available from the JSOC archive\footnote{JSOC: \url{http://jsoc.stanford.edu/}} as the data series \textit{hmi.V\_sht\_gf\_72d}. Detailed descriptions of this data product are provided by \citet{larson2015,larson18}. We next perform a temporal Fourier transform of the spherical-harmonic time series to obtain $\Phi_{\ell m}^{\omega}$, where $\omega/2\pi$ denotes the temporal frequency. We then measure the cross spectrum, $\Phi_{\ell, m}^{\omega *}\,\Phi_{\ell+\Delta\ell,m+t}^{\omega+\sigma}$, 
between two neighboring modes with quantum numbers $(n,\ell,m)$ and $(n,\ell+\Delta\ell,m+t)$. Throughout this work, we consider mode coupling only between modes of the same radial order, $n$. We therefore omit the explicit dependence on $n$ for brevity and use the mode frequency to distinguish different radial orders.
In the absence of perturbations, the cross spectrum vanishes for distinct eigenmodes. Perturbations due to solar interior flows, including MHD Rossby waves, couple neighboring modes and generate measurable cross correlations. The frequency offset, $\sigma/2\pi$, characterizes the temporal evolution of the perturbation, while the differences in harmonic degree and azimuthal order, $\Delta\ell$ and $t$, determine its spatial scales. The toroidal flow is represented as
\begin{equation}
\mathbf{U}_T=
-\sum_{s,t}
w_{st}^{\sigma}(r)\,
\hat{\mathbf r}\times\nabla_1Y_{st}(\theta,\phi),
\label{eq:uVel_main}
\end{equation}
where $w_{st}^{\sigma}(r)$ describes the radial dependence of the toroidal flow, and $Y_{st}$ denotes spherical harmonics with harmonic degree, $s$ and azimuthal order, $t$. $\boldsymbol{\nabla}_1=\hat{\theta}\partial_\theta+\frac{\hat{\phi}}{\sin\theta}\partial_\phi$, where $\hat{\theta}$ and $\hat{\phi}$ being unit vectors along increasing co-latitude $\theta$ and longitude $\phi$ respectively. Throughout this work, $(\ell,m)$ denote the harmonic degree and azimuthal order of acoustic (p) modes and surface-gravity (f) modes, while $(s,t)$ denote the inertial-wave indices. The observed cross spectrum is related to the flow through
\begin{align}
\Phi_{\ell,\, m}^{\omega *}
\Phi_{\ell+\Delta\ell,m+t}^{\omega+\sigma}=
H^\sigma_{\ell,\,\ell+\Delta\ell,\,m,\,t}(\omega)
\sum_s
\left[\int_0^{R_\odot}
K_{st}^{w}(r)\,
w_{st}^{\sigma}(r)\,dr\right],
\label{eq:kernel}
\end{align}
where $H^\sigma$ contains the mode properties, including frequencies, line-widths, and amplitudes \citep[see Equation~B2 and related details of the measurement and data-analysis procedures]{mandal_2026_TR}. Here, $K^{w}_{st}$ denotes the sensitivity kernel for toroidal flow of harmonic degree $s$ and azimuthal order $t$. Unlike our previous studies, where we employed asymptotic kernels valid in the limit $s\ll\ell$ \citep[see Equations B4-B8 of][]{mandal_2026_TR}, we use the full sensitivity kernel expression given in Equation~\ref{eq:kernel_exp} in the present analysis. This choice is necessary because our study extends to harmonic degrees as high as $s\approx40$, where the assumptions underlying the asymptotic approximation are no longer valid. The quantity enclosed in the third bracket of Equation~\ref{eq:kernel} is referred to as the B-coefficient, $B^\sigma_{st}$, following the notation introduced by \citet{woodard16}. We determine the B-coefficients from the measured cross spectra using the expression given in Equation~B11 of \citet{mandal_2026_TR}. These coefficients are then related to $w^\sigma_{st}$ through the following equation:
\begin{equation}
    B^\sigma_{st}(n,\ell)=\int_{0}^{R_\odot}\mathcal{K}^{w}_{st}(r)\,w^\sigma_{st}(r)\,dr 
    \label{eq:inv}
\end{equation}
These coefficients are obtained for each harmonic degree, $\ell$, and radial order, $n$. In this work, we consider harmonic degrees in the range $\ell\in[50,200]$, while the harmonic degree of the inertial waves spans $s=1$ to 40. We include all acoustic modes with frequencies in the range $\omega/2\pi\in[1000,5600]$ nHz and search for inertial-wave signatures over the frequency interval $\sigma/2\pi\in[-250,250]$ nHz. We consider $\Delta\ell=0$ and $\Delta\ell=3$ in our cross-correlation measurements. The selection rules described in Appendix~\ref{sec:kernel_exp} show that the mode-coupling measurement is sensitive to the toroidal component of the flow when the condition that $s+\Delta\ell$ is odd is satisfied. Therefore, the $\Delta\ell=0$ measurements probe odd-harmonic degrees, while the $\Delta\ell=3$ measurements probe even-harmonic degrees, $s$, of MHD Rossby waves. After obtaining the B-coefficients, $B^\sigma_{st}$, we solve the integral equation given by Equation~\ref{eq:inv} using a regularized least-squares (RLS) inversion with second-derivative smoothing. A detailed description of the inversion procedure is provided in Appendix~C of \citet{mandal24_DW} and \citet{mandal_2026_TR}.

To improve the sensitivity of our analysis, we divide the full 15-year HMI data set into several 2-year segments before computing the B-coefficients. The motivation for this segmented analysis is that the MHD Rossby waves we seek to detect are expected to evolve over time because their properties are influenced by the solar magnetic field, which itself undergoes significant changes over the 11-year solar cycle. Analyzing the entire 15-year time series would average over these temporal variations, broadening the spectral peaks and potentially smearing weak signals. In addition, MHD Rossby wave frequencies are expected to drift with the solar cycle, mode amplitudes can vary substantially with time, and the wave phases may not remain coherent over such a long interval. By analyzing shorter time segments, we better preserve phase coherence, reduce the effects of frequency drifts and amplitude variations, and enhance our ability to detect temporally evolving MHD Rossby-wave signatures.

\section{Results}
\begin{figure}
    \centering    
    \includegraphics[width=0.9\linewidth]{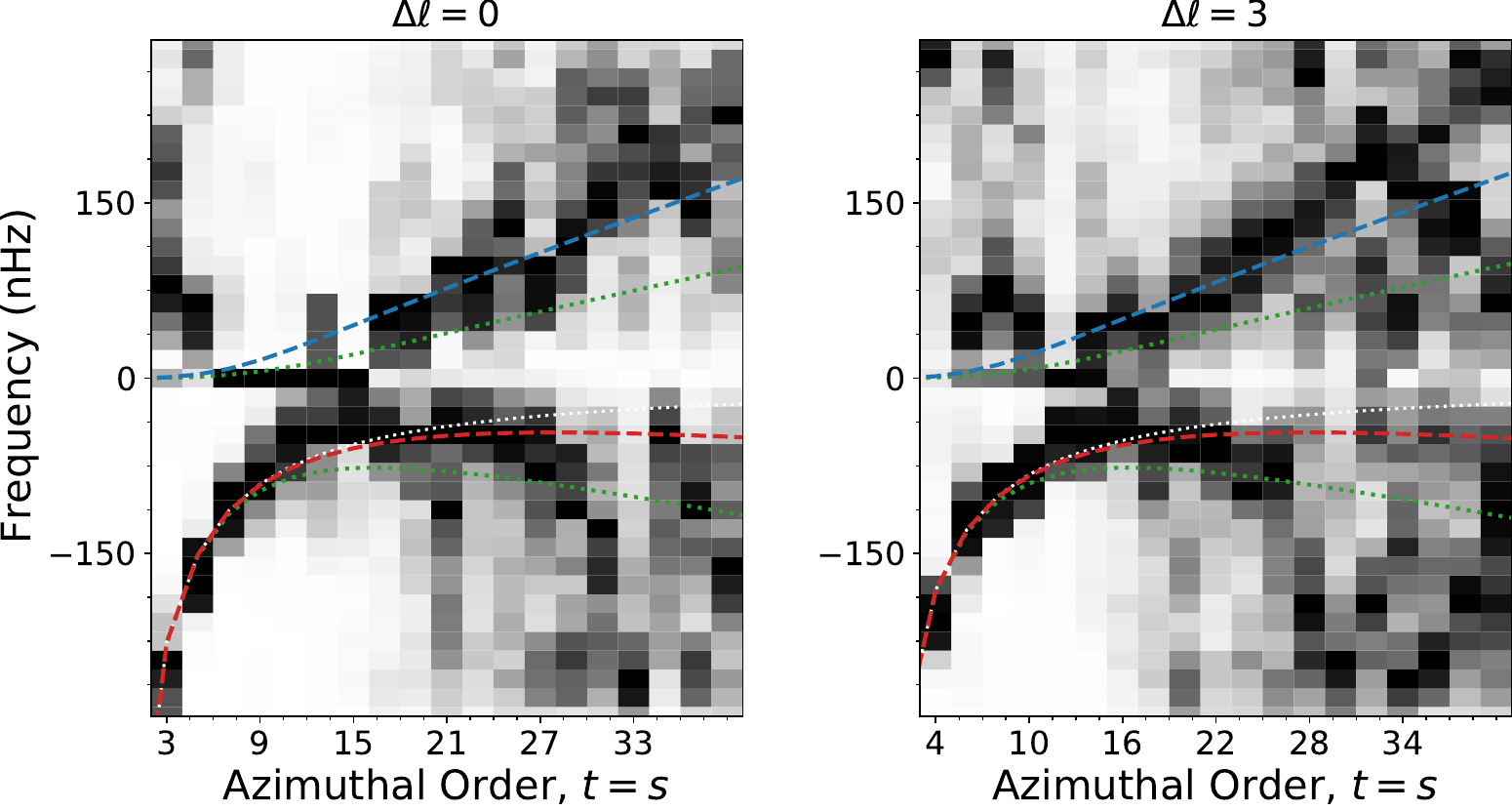}\\       
    \caption{We show the normalized power of $\vert\sum_{n,\ell}(-1)^\ell B^\sigma_{st}(n,\ell)\vert^2$ averaged over the full 15-year observational period. For each azimuthal order, $t$, the power spectrum is normalized independently for the positive- and negative-frequency branches. The square of the power corresponding to the aforementioned average value is plotted here to highlight the signal from the background. The left panel corresponds to the $\Delta\ell=0$ measurements, which capture only odd harmonic degrees of the MHD Rossby waves, while the right panel shows the $\Delta\ell=3$ measurements, which capture the even harmonic degrees. The green dotted line represents the theoretical dispersion relation calculated using Equation~\ref{eq:sigma_p} and \ref{eq:sigma_n} with an Alfvén velocity of $V_A=1156$ cm s$^{-1}$. The blue dashed line shows the corresponding positive-frequency branch for $V_A=1988$ cm~s$^{-1}$, while the red dashed line represents the negative-frequency branch for $V_A=416$ cm~s$^{-1}$. White dotted lines show the hydrodynamic dispersion relation for equatorial Rossby waves, as given by Equation~\ref{eq:disp_HD}.}
    \label{fig:B_coeff_sum}
\end{figure}

The B-coefficients, $B^\sigma_{st}(n,\ell)$, are computed for each harmonic degree, $\ell$, and radial order, $n$, from every 2-year segment of observed HMI data. In our previous work, we demonstrated that the contribution from toroidal flows to the measured B-coefficients exhibits an alternating dependence on harmonic degree, varying as $(-1)^\ell$ (see the left panel of Figure~7 in \citet{mandal24_IW}). Since our primary interest is the toroidal flow associated with MHD Rossby waves, we compensate for this alternating sign by defining the quantity $\sum_{n,\ell}(-1)^\ell B^\sigma_{st}(n,\ell)$, thereby removing the intrinsic parity dependence of the B-coefficients. This weighting ensures that the toroidal-flow contributions from different harmonic degrees are brought into phase and therefore add constructively, leading to an improved signal-to-noise ratio for the MHD Rossby-wave signal. We then calculate the power associated with the MHD Rossby-wave signal by averaging the squared magnitude of the summed B-coefficients, $|\sum_{n,\ell}(-1)^\ell B^\sigma_{st}(n,\ell)|^2$, over all 2-year segments covering the 15-year HMI data set. We present the results of this calculation in Figure~\ref{fig:B_coeff_sum}, showing the $B$-coefficients obtained from two different cross-coupling measurements with $\Delta\ell=0$ and $\Delta\ell=3$. We smooth the dispersion relation in frequency space using a boxcar function with a window width of $32$ nHz. We normalize both the positive and negative frequency branches separately for each azimuthal order, $t$, in Figure~\ref{fig:B_coeff_sum}. Throughout this work, we consider sectoral modes with $t=s$, where the harmonic degree of the inertial waves is equal to their azimuthal order. 

For both the $\Delta\ell = 0$ and $\Delta\ell = 3$ cases, we clearly identify two prominent ridges. The first is a retrograde branch at
negative frequencies. At low azimuthal orders $t$, it closely follows the dispersion relation of hydrodynamic equatorial Rossby waves
(Equation~\ref{eq:disp_HD}). For $t \gtrsim 17$, however, the observed frequencies depart from this relation and approach the MHD Rossby-wave
dispersion relation (Equation~\ref{eq:sigma_n}), indicating the influence of the magnetic field. The second ridge is a prograde branch that follows
Equation~\ref{eq:sigma_p}. At small $t$, its frequency remains close to zero, and near $t \approx 17$ it rises steeply, as the theoretical
dispersion relation predicts.

\begin{figure}
    \centering    
    \includegraphics[width=0.95\linewidth]{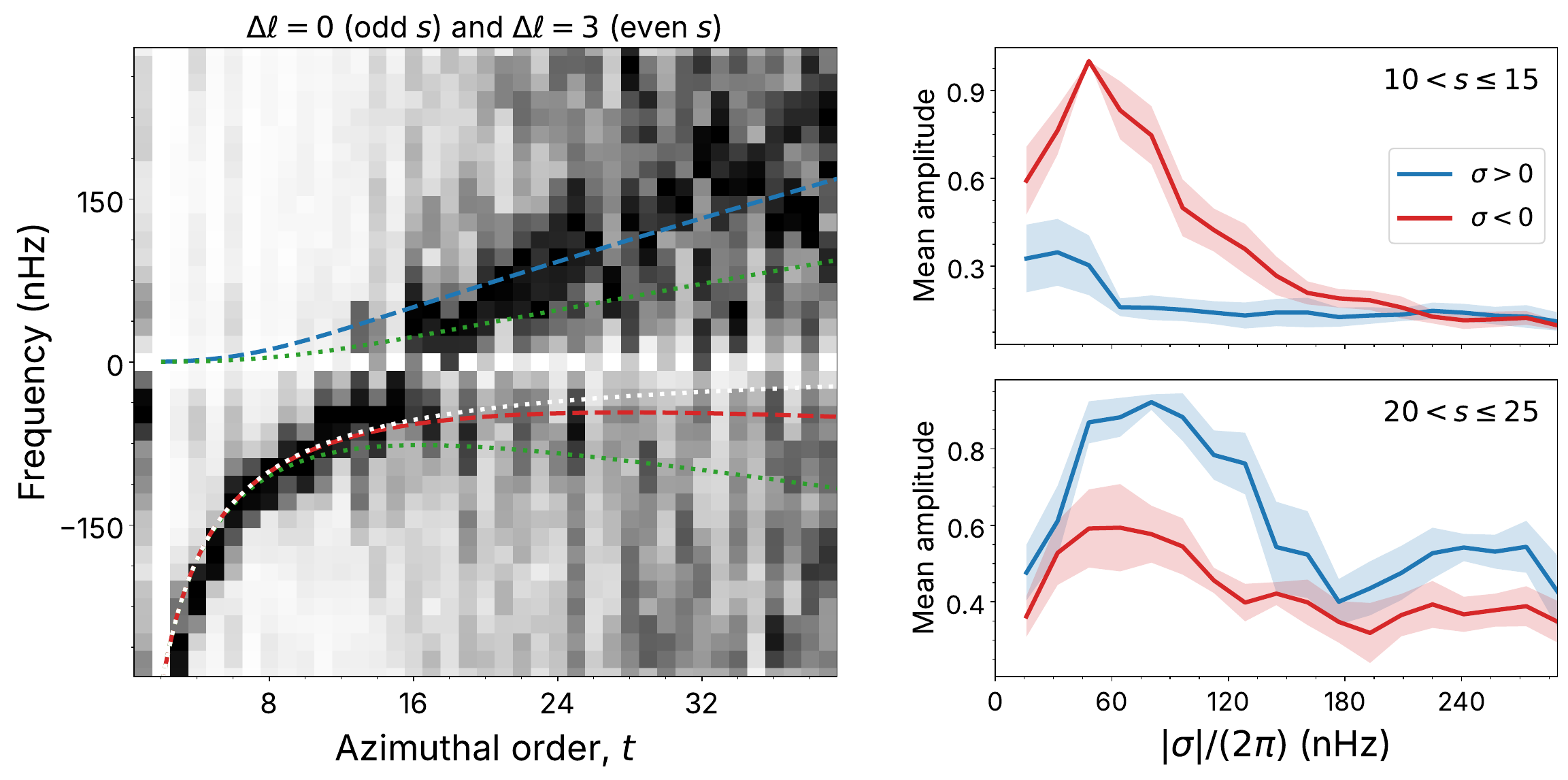}\\       
    \caption{Same as Figure~\ref{fig:B_coeff_sum}, but including both odd and even azimuthal order modes $t$ in the same figure, using a different normalization. Left panel: dispersion diagram in which the power at each azimuthal order $t$ is normalized by its maximum over the full frequency range $\sigma/2\pi \in [-250, 250]$~nHz. All colored curves are the same as in Figure~\ref{fig:B_coeff_sum}. Right: normalized mean amplitude as a function of $|\sigma|/2\pi$ for the prograde ($\sigma > 0$, blue) and retrograde ($\sigma < 0$, red) branches, averaged over $10 < t \leq 15$ (top) and $20 < t \leq 25$ (bottom). Shaded bands represent the standard error of the mean.}
    \label{fig:norm_plot}
\end{figure}

The detection of the low-$t$ prograde modes, at the near-zero frequencies predicted for the $\sigma_{+}$ branch, is particularly important. It shows that the prograde ridge is a distinct branch of MHD Rossby waves rather than a bifurcation of the equatorial Rossby-wave branch. Without these modes, the observed structure could instead be interpreted as a splitting of hydrodynamic Rossby waves into prograde and retrograde components, as
proposed by \citet{hanasoge_2026}. That study may have missed the low-$t$ prograde branch because of its normalization: the power spectrum
was normalized separately at each $t$ by a single maximum value shared by the positive- and negative-frequency components. Because the retrograde
branch is much stronger than the prograde branch for $t \leq 17$, this procedure suppresses the weaker prograde signal. To demonstrate this
effect, we apply the same normalization, dividing the power at each $t$ by its maximum over the full range $\sigma/2\pi \in [-250, 250]$~nHz
(Figure~\ref{fig:norm_plot}). As expected, the prograde branch for $t \leq 17$ nearly disappears, as does the retrograde branch for
$t > 17$, where the relative strengths of the two branches reverse. For $10 < t \leq 15$, the prograde power is only $\sim 30\%$ of the
equatorial Rossby-wave power at the same $t$. Since the equatorial Rossby modes in this range have amplitudes of
$\sim 2$~m~s$^{-1}$ \citep{mandal21}, the MHD Rossby waves at $10 < s \leq 15$ must have amplitudes of only $\sim 10$--$20$~cm~s$^{-1}$,
which explains why the prograde branch is hard to detect under this normalization. Conversely, for $20 < t \leq 25$, the fast retrograde branch carries only $\sim 60\%$ of the power of the slow prograde branch. Figure~\ref{fig:norm_plot} thus shows how strongly each branch dominates the other in different ranges of $t$. 

 
\begin{figure}
    \centering
    \includegraphics[width=0.9\linewidth]{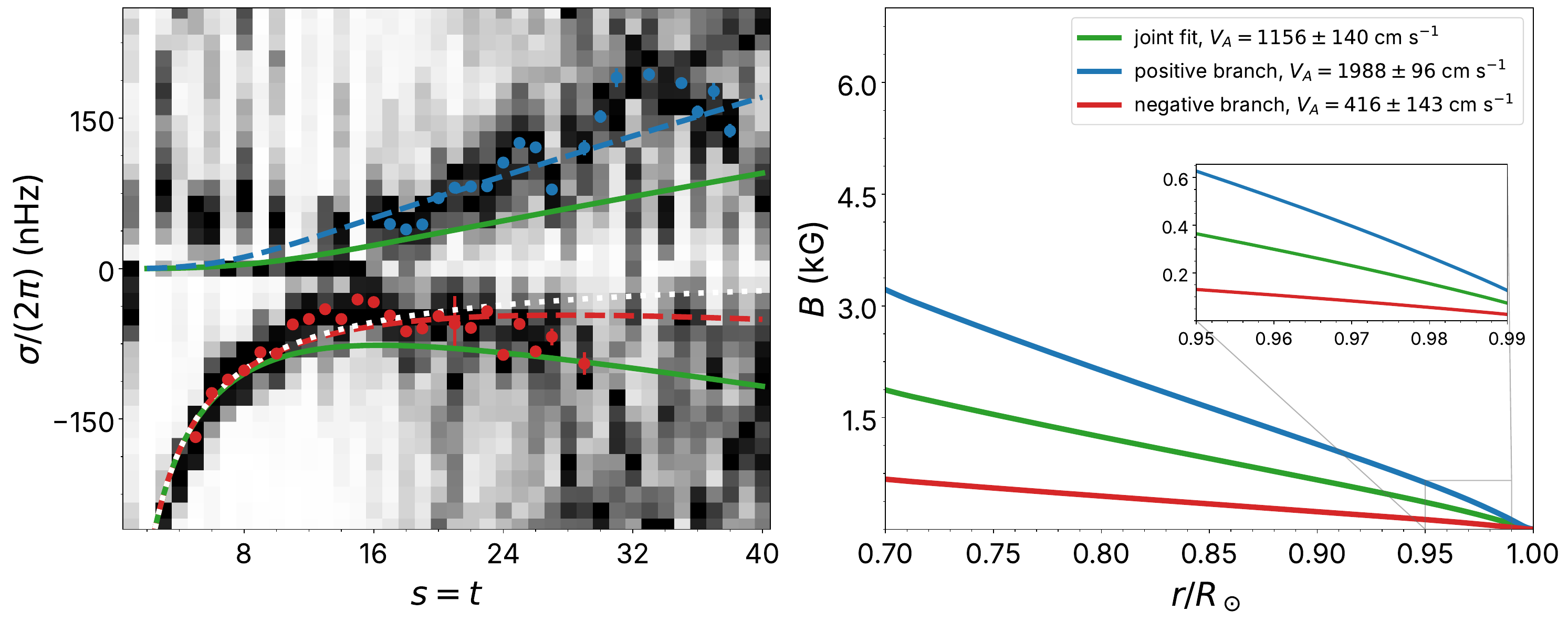}
    \caption{Left panel: fits to the frequencies from Table~\ref{tab:fit} to derive the Alfvén velocity $V_{A}$ via the formalism in Appendix~\ref{sec:fit_app}. Dashed lines indicate independent fits to positive (blue) and negative (red) frequencies. The solid green line shows a joint fit to the fast retrograde and slow prograde branches using a single shared $V_{A}$.  Right panel: Magnetic-field strength inferred from the best-fit Alfvén velocity in the left panel using the relation $B_0=V_A\sqrt{4\pi\rho}$, where the density $\rho$ is taken from Model S. The inset provides a magnified view of the inferred magnetic-field strength in the NSSL. The fitted values of $V_A$, along with their uncertainties, are mentioned in the legend of the right panel. Different colors represent different values of $V_A$, with a consistent color scheme used in both panels.}
    \label{fig:vA_fit}
\end{figure}

We model the observed power spectra using a Lorentzian profile with a constant background (see Equation~\ref{eq:fit_eqn} in the Appendix). Table~\ref{tab:fit} lists the best-fit parameters and their uncertainties, and Figures~\ref{fig:fit_pos} and \ref{fig:fit_neg} in the Appendix show representative fits for the slow prograde and fast retrograde branches, respectively. For the slow prograde branch, we restrict the analysis to modes with harmonic degree $s \geq 17$, because the mode frequencies approach zero at lower degrees. For the fast retrograde branch, we restrict our analysis to $5 \leq s \leq 29$, as retrograde modes become excessively noisy at harmonic degrees $s>29$.  The low-degree modes of fast retrograde branch have been studied previously by \citet{mandal2020,mandal21}. Table~\ref{tab:fit} shows that the central frequencies are much better constrained than the line widths: the uncertainty in frequency, $\sigma/(2\pi)$ is typically only a few nHz, whereas the uncertainty in line widths, $\Gamma/(2\pi)$ is about three to five times larger. This difference reflects how each parameter depends on the shape of the line. The central frequency is set mainly by the location of the peak, where the power, and hence the weight in the fit, is greatest. Any shift in $\sigma$ also changes the two flanks of the profile in opposite directions. For a symmetric profile, $\sigma$ is also nearly uncorrelated with the amplitude and the background. The line width, by contrast, depends mainly on the wings of the profile, where the power is lowest and noise matters most, and it is strongly correlated with both the amplitude and the background. Moreover, each two-year time segment gives a frequency resolution of $\approx 16$~nHz, so a typical line spans only three to five frequency bins, and its width is poorly sampled. Finally, because the spectra were smoothed in frequency before fitting, the lines are artificially broadened, and the fitted values of $\Gamma/(2\pi)$ should therefore be regarded as upper limits on the intrinsic line widths.

\begin{deluxetable}{ccccc}
\label{tab:fit}
\setlength{\tabcolsep}{12pt}
\tablecaption{Fitted frequencies and line-widths of the MHD Rossby-wave branches\label{tab:mhd_rossby_fits}. The Frequency (fast) and Frequency (slow) columns denote the frequencies of the fast retrograde and slow prograde modes, respectively. Similarly, Line width (fast) and Line width (slow) denote the line widths of the fast and slow modes, respectively. The symbol $\cdots$ indicates that a reliable fit could not be obtained for the corresponding mode.}
\tablehead{
\colhead{$s$} &
\colhead{Frequency (slow)} &
\colhead{Line width (slow)} &
\colhead{Frequency (fast)} &
\colhead{Line width (fast)}\\
\colhead{} &
\colhead{(nHz)} &
\colhead{(nHz)} &
\colhead{(nHz)} &
\colhead{(nHz)}
}
\startdata
17 & $44.42 \pm 3.63$ & $63.74 \pm 14.24$ & $-46.73 \pm 1.52$ & $56.58 \pm 5.74$ \\
18 & $39.09 \pm 1.64$ & $54.53 \pm 6.33$ & $-62.60 \pm 3.12$ & $87.19 \pm 13.40$ \\
19 & $44.03 \pm 3.64$ & $55.84 \pm 13.91$ & $-59.60 \pm 4.14$ & $72.15 \pm 16.68$ \\
20 & $70.27 \pm 2.36$ & $72.12 \pm 9.56$ & $-47.37 \pm 5.64$ & $37.89 \pm 18.20$ \\
21 & $80.70 \pm 4.44$ & $52.64 \pm 16.46$ & \nodata & \nodata \\
22 & $81.86 \pm 4.42$ & $75.20 \pm 18.37$ & $-59.09 \pm 2.22$ & $67.42 \pm 8.77$ \\
23 & $82.11 \pm 3.76$ & $85.93 \pm 16.45$ & $-42.51 \pm 2.32$ & $61.65 \pm 9.07$ \\
24 & $105.73 \pm 4.45$ & $74.99 \pm 19.55$ & $-86.00 \pm 4.44$ & $48.20 \pm 16.72$ \\
25 & $125.30 \pm 5.42$ & $112.22 \pm 31.93$ & $-55.21 \pm 1.78$ & $43.98 \pm 6.59$ \\
26 & $120.91 \pm 3.43$ & $50.86 \pm 13.72$ & $-82.61 \pm 4.81$ & $53.53 \pm 18.04$ \\
27 & $78.87 \pm 4.48$ & $48.53 \pm 16.16$ & $-67.99 \pm 8.35$ & $79.14 \pm 34.76$ \\
29 & $120.59 \pm 7.56$ & $50.77 \pm 30.24$ & $-94.77 \pm 11.19$ & $44.44 \pm 40.01$ \\
30 & $151.51 \pm 6.18$ & $172.45 \pm 64.65$ & \nodata & \nodata \\
31 & $190.42 \pm 9.49$ & $273.28 \pm 133.17$ & \nodata & \nodata \\
33 & $193.63 \pm 6.18$ & $158.25 \pm 44.45$ & \nodata & \nodata \\
35 & $185.01 \pm 4.53$ & $82.35 \pm 21.58$ & \nodata & \nodata \\
36 & $156.40 \pm 6.46$ & $273.28 \pm 150.61$ & \nodata & \nodata \\
37 & $176.88 \pm 8.39$ & $218.24 \pm 103.26$ & \nodata & \nodata \\
38 & $137.42 \pm 6.80$ & $25.95 \pm 32.13$ & \nodata & \nodata \\
\enddata
\end{deluxetable}

We fit the theoretical dispersion relations (Equations~\ref{eq:sigma_p} and \ref{eq:sigma_n}) to the measured frequencies by minimizing the misfit (Appendix~\ref{sec:fit_app}), with the Alfv\'{e}n speed $V_A$ as the only free parameter. Fitted separately,
the two branches yield $V_A = 1988 \pm 96$~cm~s$^{-1}$ for the slow prograde branch and $V_A = 416 \pm 143$~cm~s$^{-1}$ for the fast
retrograde branch, whereas a joint fit to both branches gives $V_A = 1156 \pm 140$~cm~s$^{-1}$. Figure~\ref{fig:vA_fit} compares the
resulting dispersion relations with the measured frequencies. The fast retrograde branch is less tightly
constrained because it follows the hydrodynamic Rossby-wave dispersion relation at low $t$ and is therefore insensitive to $V_A$ there. Only the
few modes at high $t$, where the branch departs from the hydrodynamic relation, constrain the field. The discrepancy between the separate estimates of Alfv\`{e}n speed may reflect the limitations of the simplified field configuration assumed in the model, $B_\phi = B_0 \sin\theta$, which has no radial dependence and neglects
any poloidal component. A more realistic treatment would require a general field geometry with both radial and latitudinal variations, as
well as differential rotation. Indeed, recent simulations by \citet{gustavo_2026_MR} show that the strength, topology, and spatial
distribution of large-scale internal magnetic fields strongly shape the properties and dispersion relations of MHD Rossby waves.

With these caveats in mind, we convert the fitted Alfv\'{e}n speeds into field strengths using $B = V_A\sqrt{4\pi\rho}$ and the Model~S density
profile. Assuming a depth-independent $V_A$, the inferred field strength increases with depth, following the inward increase in density
(Figure~\ref{fig:vA_fit}, right panel). The smallest best-fit value, $V_A = 416$~cm~s$^{-1}$, implies $B \approx 56$~G at $0.98\,R_\odot$,
whereas the largest yields $B \approx 3$~kG near the tachocline. For comparison, \citet{trelles_2021} report a near-surface quiet-Sun field of
$\approx 46$~G, and previous studies have inferred fields of $4$--$5$~kG near the tachocline \citep{hanasoge_2026_MR, zhao_26_MR}.
These values should be regarded as illustrative extrapolations rather than direct measurements of the field at different depths.

\begin{figure}
     \centering
     \includegraphics[width=0.93\linewidth]{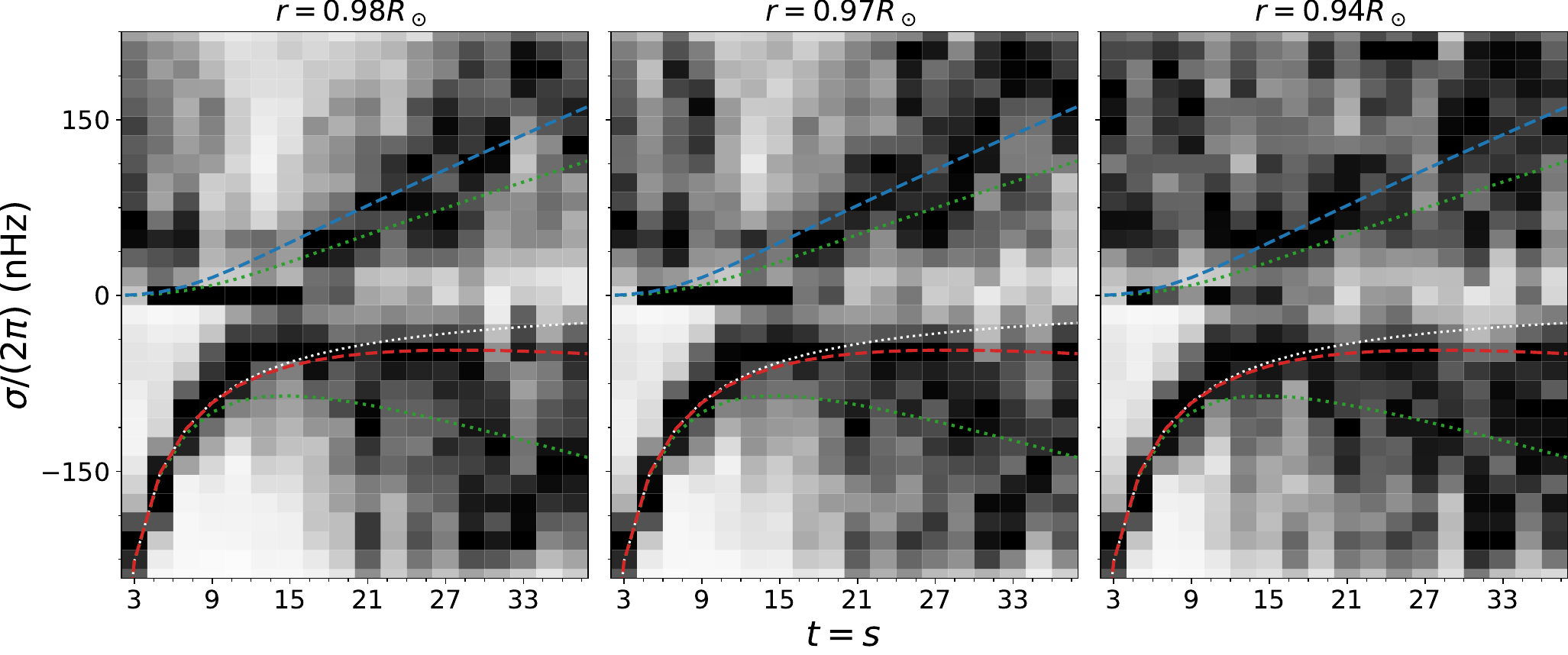}
     \caption{We show the normalized power spectra obtained from the inverted radial profiles of $w^\sigma_{st}$ using the B-coefficients, $B^\sigma_{st}$, derived from the $\Delta\ell=0$ measurements. The normalization is performed in the same manner as in Figure~\ref{fig:B_coeff_sum}. The results are shown for three different depths, as indicated in the title of each panel. Colored curves are as in Figure~\ref{fig:B_coeff_sum}.}
     \label{fig:inv}
 \end{figure}

We next investigate the depth dependence of the detected modes. At each frequency bin, $\sigma/2\pi$, we invert the measured B-coefficients, $B^\sigma_{st}$, to recover the radial profile of $w^\sigma_{st}$, which represents the toroidal component of the flow (Equation~\ref{eq:uVel_main}). The inversions are performed independently for each 2-year data segment, and the resulting profiles are averaged over the full 15-year observational period to obtain $\overline{w^\sigma_{st}}$. Figure~\ref{fig:inv} shows the power of these averaged inverted profiles at depths ranging from $0.98\,R_\odot$ to $0.94\,R_\odot$. Both the prograde and retrograde branches remain clearly detectable down to $0.97\,R_\odot$, indicating that the MHD Rossby-wave signatures are strongest in the shallow convection zone, particularly within and near the near-surface shear layer (NSSL).

At greater depths, the mode signatures become progressively less distinct. In particular, at $0.94\,R_\odot$, the higher azimuthal-order modes are increasingly difficult to distinguish from the background because of their weaker amplitudes and the resulting lower signal-to-noise ratio. While the retrograde branch remains detectable down to approximately $0.94\,R_\odot$ for $t\leq17$, the prograde branch becomes substantially noisier. This difference in detectability may indicate that the MHD Rossby-wave signatures are predominantly confined to the near-surface layers, or that their detection at greater depths is limited by reduced observational sensitivity. In contrast, the stronger low-degree modes ($t\lesssim17$), with amplitudes of approximately $1$--$2~\text{m s}^{-1}$, appear to extend considerably deeper into the convection zone \citep[see also the discussion of the depth dependence of low-degree retrograde modes in][]{mandal24_IW}. The averaging kernels associated with our inversions are shown in Figure~\ref{fig:avg_kernel}.

\section{Discussion and Conclusion}
We detect two distinct ridges in the power spectrum that are consistent with the theoretically predicted signatures of magnetohydrodynamic (MHD)
Rossby waves. Their observed dispersion relations are approximately reproduced by analytical solutions of the MHD shallow-water equations
\citep{zaqa07}. Depending on the density adopted to convert the inferred Alfv\'{e}n speeds into magnetic-field strengths, we obtain characteristic
fields of $56$~G at $0.98\,R_\odot$, broadly consistent with expectations for the near-surface layers. If the same Alfv\'{e}n speeds
were to extend down to the tachocline, the substantially higher density there would imply field strengths of up to $\sim 3$~kG. These estimates,
however, rest on a dispersion relation that assumes an unstratified medium and a simplified, purely toroidal field, and neglects differential
rotation. The dispersion relation may differ substantially for a more general configuration that includes both toroidal and poloidal components,
stratification, and differential rotation. Because the high-$s$ modes are confined close to the equator, differential rotation and the low-latitude
field configuration are likely to have a particularly strong influence on their properties. The current model also does not fully describe the data.
When fitted separately, the positive- and negative-frequency branches are each well described by a single Alfv\'{e}n speed, $V_A$, but the two
best-fit values differ, and a joint fit with a common $V_A$ performs noticeably worse, particularly for the slow prograde branch. The two branches also differ in power. For $10 < s \leq 15$, the positive-frequency branch carries less power than the negative-frequency
branch, whereas for $17 < s \leq 25$ the opposite holds (Figure~\ref{fig:norm_plot}, right panel). The first of these ranges lies
close to $s \approx 8$--$12$, where the equatorial Rossby modes reach their largest amplitudes, of order $2$~m~s$^{-1}$ \citep[][Table~1]{mandal21}.
Explaining this asymmetry requires a model of how the modes are excited and damped. Linear eigenvalue analyses such as that of \citet{zaqa07}
predict mode frequencies but not amplitudes, so the asymmetry will likely require simulations in which MHD Rossby waves are excited
self-consistently, such as those of \citet{gustavo_2026_MR}. These discrepancies indicate that the theory is still missing some physics. Extending it to realistic solar conditions would not only help explain these features but could also yield more robust constraints on the strength and structure of the Sun's internal magnetic field.

Our depth-dependent analysis detects these modes primarily in the near-surface shear layer (NSSL), above $0.95\,R_\odot$, but does not
reliably trace them into the deeper convection zone or the tachocline. This does not necessarily mean that the modes are absent at greater
depths, because the sensitivity of our inversions decreases in the deeper interior. Moreover, the high-degree modes ($s \geq 17$) have amplitudes of
only $\sim 20$~cm~s$^{-1}$, which makes them particularly difficult to detect at depth with the current analysis. Determining whether the
modes extend through a substantial fraction of the convection zone is therefore essential for understanding their physical origin and their
role in solar dynamics. The simulations of \citet{gustavo_2026_MR} underscore this point: they show that the dispersion relations of MHD
Rossby modes are sensitive to the local magnetic-field strength. If the modes are confirmed to extend to greater depths, they could therefore
constrain the strength of the Sun's internal magnetic field and how it varies with radius and latitude, a regime that has remained largely
inaccessible to p-mode helioseismology.

The solar-cycle variations of the low-$t$ modes ($t < 17$) have been investigated by \citet{waidele23} and \citet{lekshmi_26}, who found that
their frequencies are highest at solar minimum and lowest at solar maximum, a clear anti-correlation with the cycle. Since the frequencies
of MHD Rossby modes are highly sensitive to the magnetic-field strength, which evolves over the cycle, these earlier results may already contain
signatures of MHD Rossby waves. We find that the high-$t$ modes ($t \geq 17$) are better characterized by dividing the 15-year HMI dataset into 2-year segments, computing a power spectrum for each segment, and averaging the resulting spectra. This is likely because these modes are short-lived. For a stochastically excited, damped mode, extending the time series beyond the mode lifetime does not sharpen the spectral peak; instead, the peak is spread over many frequency bins, each subject to large realization noise, so it appears as a cluster of random spikes. Using 2-year segments retains sufficient frequency resolution ($\sim$16 nHz) to resolve the mode profiles, while averaging over $\sim 7$ segments reduces the realization noise by a factor of $\sim\sqrt{7} \approx 2.6$, yielding a smoother and more reliable estimate of the mode parameters.

The observed mode frequencies may have implications for the origin of intermediate-term periodicities in solar activity, including the Rieger-type periodicity. Several detected MHD Rossby-wave frequencies overlap with the range of observed periodicities. In particular, the slow prograde mode with $s=t=22$, which is of magnetic origin, has a period comparable to the $\sim154$-day Rieger periodicity. The retrograde mode with $s=t=11$, by contrast, is predominantly hydrodynamic, with only a weak magnetic modification, but also falls within the range of observed Rieger-type periodicities. These modes therefore represent promising candidates for further investigation into the relationship between Rossby waves and solar activity. However, a separate population of MHD Rossby waves may also exist near the tachocline, as suggested by studies of long-term clustering patterns in solar active regions \citep[see, e.g.,][]{zhao_26_MR}. Some of these deeper modes may likewise have frequencies corresponding to Rieger-type periodicities \citep{gurgenashvili_2016}. Previous theoretical studies have invoked MHD Rossby waves in the tachocline to explain such quasi-periodic variations \citep{zaqa_mag_rossby2010,gurgenashvili_2016}. This possibility is particularly relevant in light of recent observational evidence suggesting that the solar dynamo operates deep within the convection zone or near the tachocline \citep{kosovichev2019,mandal26}. Magnetic fields stored in the tachocline could interact with Rossby waves in this region, potentially influencing their properties and contributing to the range of periodicities observed in solar activity. The shallow-water MHD Rossby-wave theory approximately reproduces the observed dispersion relations of both prograde and retrograde near-surface modes, providing a framework for interpreting these modes. Our analysis also offers initial observational constraints on their depth dependence, motivating future helioseismic searches for analogous modes near the tachocline. Detecting such modes would test proposed links between MHD Rossby waves, magnetic-flux emergence, the solar dynamo, and intermediate-term activity periodicities \citep{zaqa_2015,dikpati2018}.

\begin{acknowledgments}
 The work was partially supported by NASA Heliophysics Research grants 80NSSC25K7755, 80NSSC20K1320, and 80NSSC22M0162. K.M. acknowledges valuable discussions with Mausumi Dikpati from HAO, NCAR, and Teimuraz Zaqarashvili from the University of Graz.
 \end{acknowledgments}

\appendix
\restartappendixnumbering
\section{Expression for the Sensitivity Kernel}\label{sec:kernel_exp}
The full expression of the sensitivity kernel is given below
\begin{align}
    \mathcal{K}^{w}_{st}(r)=\frac{\rho\,r}{4\sqrt{\pi}}\left(1-(-1)^{\ell+\ell^\prime+s}\right)\,\ell^\prime\,(\ell^\prime+1)\sqrt{(2\ell^\prime+1)(2\ell+1)}
    \begin{pmatrix}
\ell^\prime & s & \ell \nonumber\\
-1 & 0 & 1
\end{pmatrix}\\
\left(-UU^\prime+VU^\prime+UV^\prime -\frac{VV^\prime}{2}[\ell^\prime(\ell^\prime+1)+\ell(\ell+1)-s(s+1)]\right)
\label{eq:kernel_exp}
\end{align}
where $\mathcal{K}^{w}_{st}$ is the sensitivity kernel that describes the coupling between two neighboring modes, $(n,\ell,m)$ and $(n,\,\ell^\prime,\,m+t)$. This expression is a modified version of Equation~53 of \citet{hanasoge18}, with several terms already incorporated into the $H^\sigma$ factor, whose expression is provided in Equation~B2 of \citet{mandal_2026_TR}. The quantities $U$ and $V$ represent the radial and horizontal components of the eigenfunction for the mode $(n,\,\ell,\,m)$, while $(U^\prime,\, V^\prime)$ correspond to the mode $(n,\,\ell^\prime,\,m+t)$. The factor $(1-(-1)^{\ell+\ell^\prime+s})$ in Equation~\ref{eq:kernel_exp} imposes the selection rule that $\ell+\ell^\prime+s$ must be odd for the coupling to be non-zero. Equivalently, this condition can be written as $s+\Delta\ell$ being odd, where $\Delta\ell=\ell^\prime-\ell$.

\section{Mode Properties} \label{sec:fit_app}
\begin{figure}
    \centering
    \includegraphics[width=0.95\linewidth]{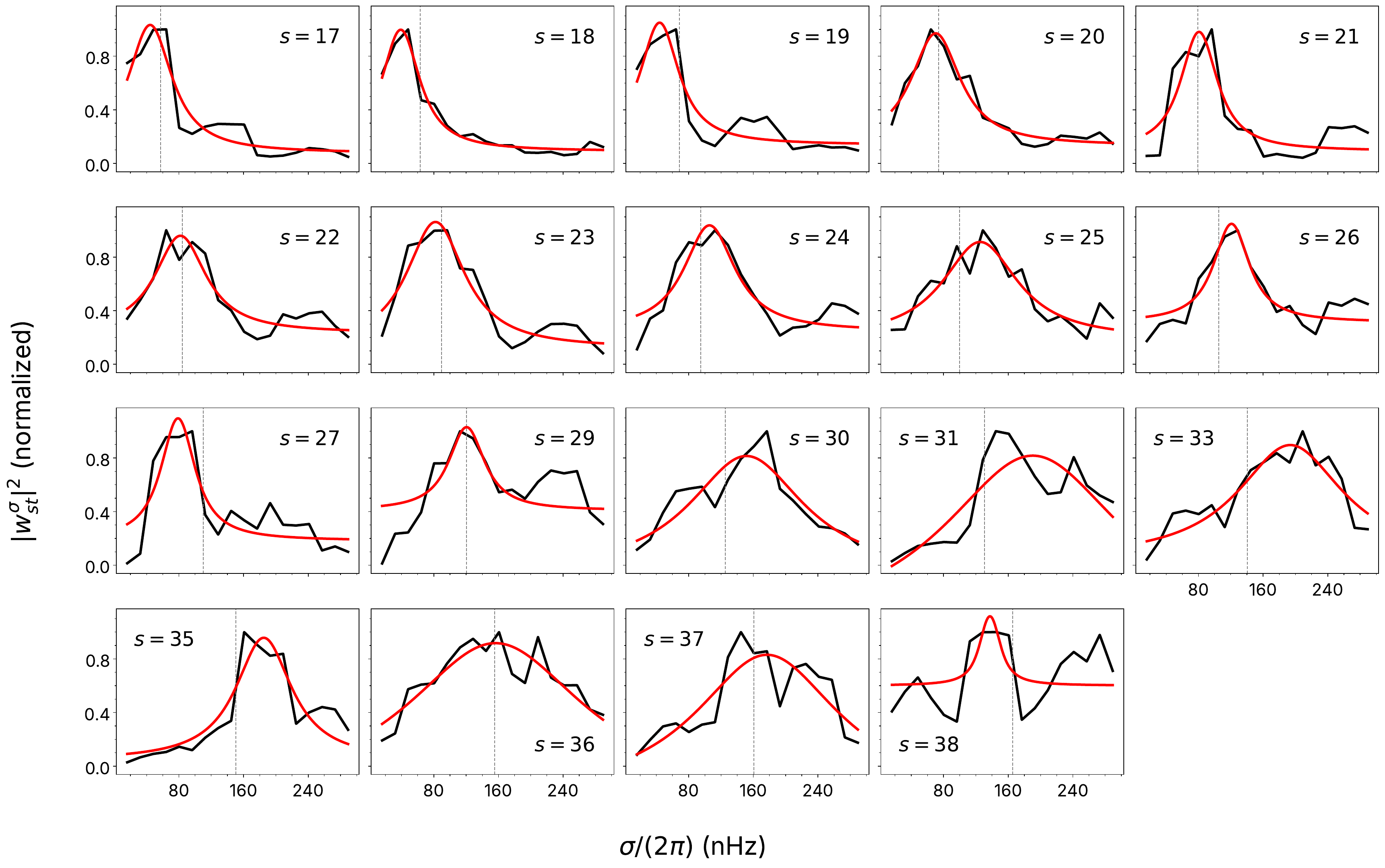}
    \caption{Fitted spectra for the slow prograde branch. The observed power is shown by the black solid line, and the best-fit profiles are indicated by the red solid line. The vertical dashed line indicates the theoretical frequency calculated using Equation~\ref{eq:sigma_p} with an Alfvén velocity of $V_A=1988$ cm s$^{-1}$.}
    \label{fig:fit_pos}
\end{figure}

\begin{figure}
    \centering
    \includegraphics[width=0.95\linewidth]{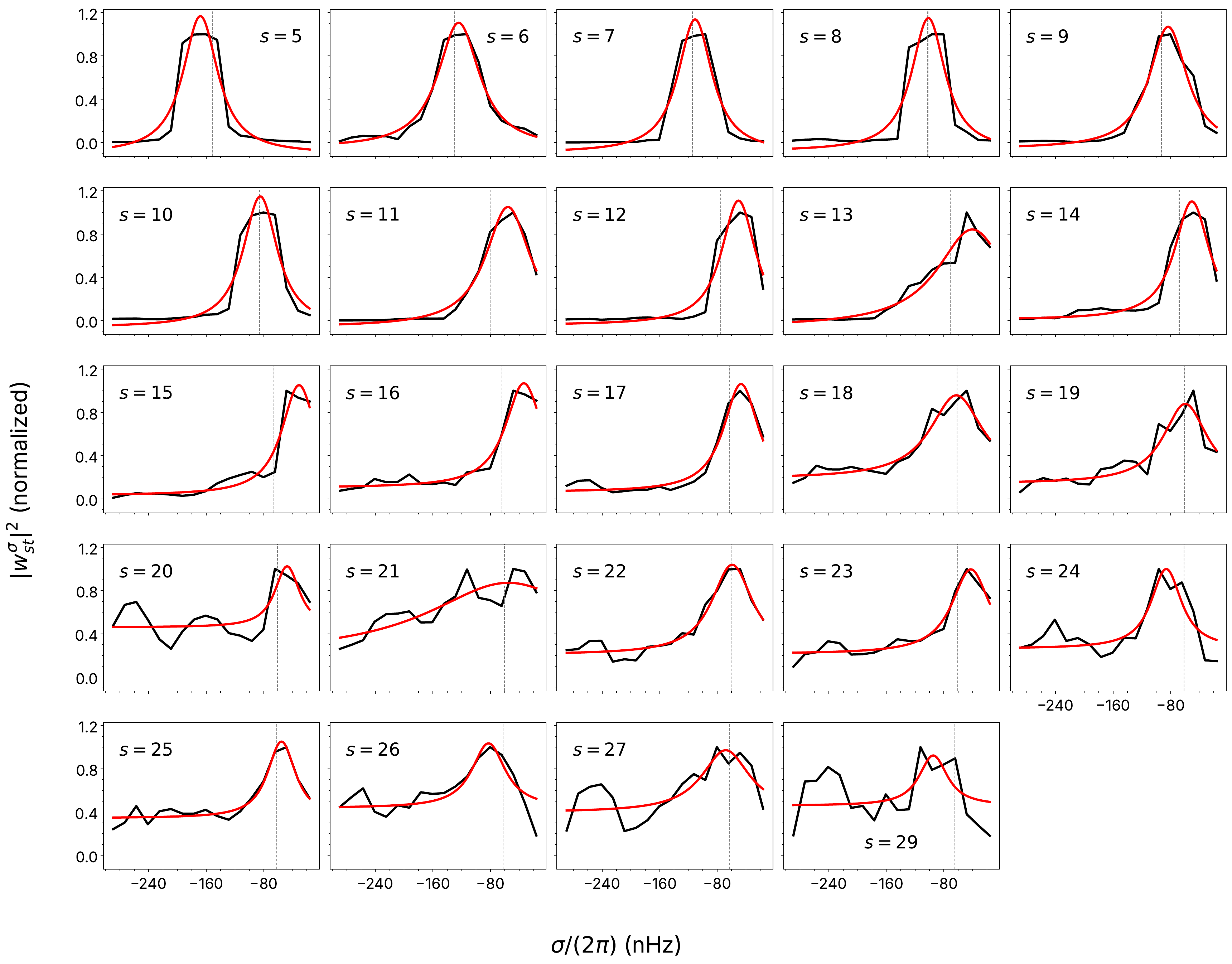}
    \caption{Fitted spectra for the fast retrograde branch. All other details are the same as in Figure~\ref{fig:fit_pos}. The vertical dashed line indicates the theoretical frequency calculated using Equation~\ref{eq:sigma_n} with an Alfvén velocity of $V_A=416$ cm s$^{-1}$.}
    \label{fig:fit_neg}
\end{figure}

To determine the frequencies and linewidths of the MHD Rossby modes, we fit the spectrum at each harmonic degree with a Lorentzian profile plus a
constant background,
\begin{equation}
F(\sigma) = \frac{A}{1 + \left[(\sigma - \sigma_0)/(\Gamma/2)\right]^2} + C,
\label{eq:fit_eqn}
\end{equation}
where $\sqrt{A}$ is the mode amplitude, $\sigma_0/2\pi$ is the central frequency, $\Gamma/2\pi$ is the full width at half maximum, and $C$ is
the background power. The best-fit parameters are listed in Table~\ref{tab:fit}, and the fitted spectra for the positive- and
negative-frequency branches are shown in Figures~\ref{fig:fit_pos} and \ref{fig:fit_neg}, respectively.

We then estimate the Alfv\'{e}n speed $V_A$ by minimizing the reduced misfit
\begin{equation}
\chi^2(V_A) = \frac{1}{N_{\rm modes} - 1} \sum_{s}
\left[ \frac{\sigma_s(V_A) - \sigma_{0;s}}{\delta\sigma_{0;s}} \right]^2,
\label{eq:chi_va}
\end{equation}
where $\sigma_{0;s}$ and $\delta\sigma_{0;s}$ represent the fitted central frequencies and associated uncertainties for a given harmonic degree $s$ from Equation~(\ref{eq:fit_eqn}), $\sigma_s(V_A)$ is the theoretical dispersion relation (Equations~\ref{eq:sigma_p} and \ref{eq:sigma_n}), and $N_{\rm modes}$ is
the number of modes included in the fit. We fit the two branches either separately or jointly with a single shared $V_A$, using the
\texttt{scipy.optimize.least\_squares} routine.

The averaging kernels of our inversion are shown in Figure~\ref{fig:avg_kernel}; their derivation for the regularized
least-squares (RLS) inversion is described in Appendix~D of \citet{mandal24_DW}.


\begin{figure}    
    \centering
    \includegraphics[width=0.6\linewidth]{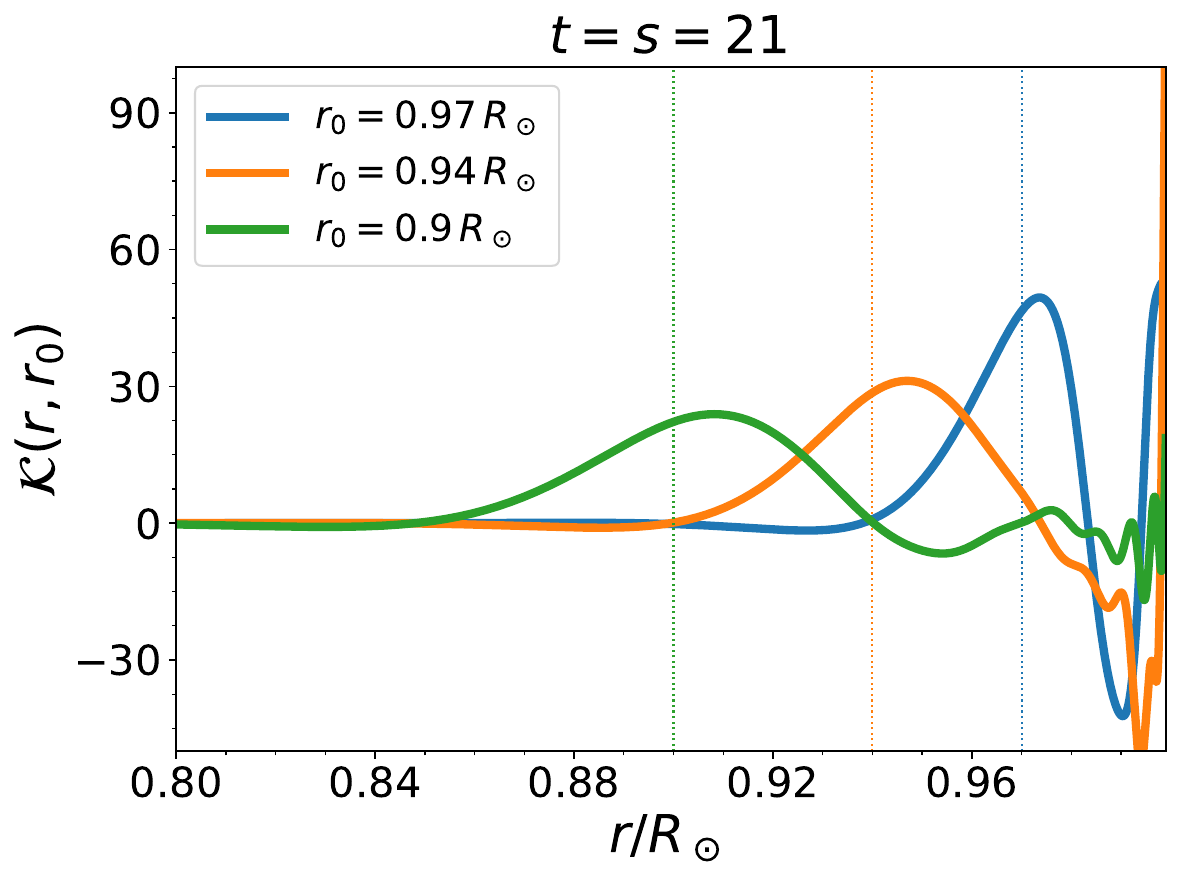}
    \caption{Averaging kernels, $\mathcal{K}(r,r_0)$ for three target depths are shown in different colors, as indicated in the legend, with the target depths, $r_0$ marked by dotted lines.}
    \label{fig:avg_kernel}
\end{figure}

\bibliography{references}{}

@ARTICLE{kosovichev2019,
  author = {{Kosovichev}, Alexander G. and {Pipin}, Valery V.},
  title = {Dynamo Wave Patterns inside of the Sun Revealed by Torsional Oscillations},
  journal = {\apjl},
  year = {2019},
  volume = {871},
  pages = {L20},
  number = {2},
  month = feb,
  eid = {L20},
  adsurl = {https://ui.adsabs.harvard.edu/abs/2019ApJ...871L..20K},
  doi = {10.3847/2041-8213/aafe82}
}

@ARTICLE{mandal_2026_TR,
       author = {{Mandal}, Krishnendu},
        title = "{Detection and Characterization of Thermal Rossby Waves in the Solar Interior}",
      journal = {\apjl},
         year = 2026,
        month = jul,
       volume = {1005},
       number = {1},
          eid = {L11},
        pages = {L11},
          doi = {10.3847/2041-8213/ae7973},
       adsurl = {https://ui.adsabs.harvard.edu/abs/2026ApJ..1005L..11M}
}

@ARTICLE{woodard_14,
       author = {{Woodard}, M.},
        title = "{Detectability of Large-Scale Solar Subsurface Flows}",
      journal = {\solphys},
         year = 2014,
        month = apr,
       volume = {289},
       number = {4},
        pages = {1085-1100},
          doi = {10.1007/s11207-013-0386-5},
       adsurl = {https://ui.adsabs.harvard.edu/abs/2014SoPh..289.1085W}
}

@ARTICLE{hanasoge_2026_MR,
       author = {{Hanasoge}, Shravan and {Hanson}, Christopher},
        title = "{Evidence for global-scale magnetically modified Rossby waves in the Sun}",
      journal = {Nature Astronomy},
         year = 2026,
        month = may,
       volume = {10},
        pages = {636-643},
          doi = {10.1038/s41550-026-02794-w},
       adsurl = {https://ui.adsabs.harvard.edu/abs/2026NatAs..10..636H}
}

@ARTICLE{guerrero_2016_tacho,
       author = {{Guerrero}, G. and {Smolarkiewicz}, P.~K. and {de Gouveia Dal Pino}, E.~M. and {Kosovichev}, A.~G. and {Mansour}, N.~N.},
        title = "{On the Role of Tachoclines in Solar and Stellar Dynamos}",
      journal = {\apj},
         year = 2016,
        month = mar,
       volume = {819},
       number = {2},
          eid = {104},
        pages = {104},
          doi = {10.3847/0004-637X/819/2/104},
archivePrefix = {arXiv},
       eprint = {1507.04434},
 primaryClass = {astro-ph.SR},
       adsurl = {https://ui.adsabs.harvard.edu/abs/2016ApJ...819..104G}
}

@ARTICLE{dikpati_2001,
       author = {{Dikpati}, Mausumi and {Gilman}, Peter A.},
        title = "{Flux-Transport Dynamos with {\ensuremath{\alpha}}-Effect from Global Instability of Tachocline Differential Rotation: A Solution for Magnetic Parity Selection in the Sun}",
      journal = {\apj},
         year = 2001,
        month = sep,
       volume = {559},
       number = {1},
        pages = {428-442},
          doi = {10.1086/322410},
       adsurl = {https://ui.adsabs.harvard.edu/abs/2001ApJ...559..428D}
}

@ARTICLE{browning_2006,
       author = {{Browning}, Matthew K. and {Miesch}, Mark S. and {Brun}, Allan Sacha and {Toomre}, Juri},
        title = "{Dynamo Action in the Solar Convection Zone and Tachocline: Pumping and Organization of Toroidal Fields}",
      journal = {\apjl},
         year = 2006,
        month = sep,
       volume = {648},
       number = {2},
        pages = {L157-L160},
          doi = {10.1086/507869},
archivePrefix = {arXiv},
       eprint = {astro-ph/0609153},
 primaryClass = {astro-ph},
       adsurl = {https://ui.adsabs.harvard.edu/abs/2006ApJ...648L.157B}
}

@ARTICLE{zaqa_2015,
       author = {{Zaqarashvili}, Teimuraz V. and {Oliver}, Ramon and {Hanslmeier}, Arnold and {Carbonell}, Marc and {Ballester}, Jose Luis and {Gachechiladze}, Tamar and {Usoskin}, Ilya G.},
        title = "{Long-term variation in the Sun's activity caused by magnetic Rossby waves in the tachocline}",
      journal = {\apjl},
         year = 2015,
        month = jun,
       volume = {805},
       number = {2},
          eid = {L14},
        pages = {L14},
          doi = {10.1088/2041-8205/805/2/L14},
archivePrefix = {arXiv},
       eprint = {1505.02652},
 primaryClass = {astro-ph.SR},
       adsurl = {https://ui.adsabs.harvard.edu/abs/2015ApJ...805L..14Z}
}

@ARTICLE{raphaldini_2020,
       author = {{Raphaldini}, Breno and {Medeiros}, Everton and {Raupp}, Carlos F.~M. and {Teruya}, Andre Seiji},
        title = "{A New Mechanism for Maunder-like Solar Minima: Phase Synchronization Dynamics in a Simple Nonlinear Oscillator of Magnetohydrodynamic Rossby Waves}",
      journal = {\apjl},
         year = 2020,
        month = feb,
       volume = {890},
       number = {1},
          eid = {L13},
        pages = {L13},
          doi = {10.3847/2041-8213/ab71fd},
       adsurl = {https://ui.adsabs.harvard.edu/abs/2020ApJ...890L..13R}
}

@ARTICLE{choudhuri_2012,
       author = {{Choudhuri}, Arnab Rai and {Karak}, Bidya Binay},
        title = "{Origin of Grand Minima in Sunspot Cycles}",
      journal = {\prl},
         year = 2012,
        month = oct,
       volume = {109},
       number = {17},
          eid = {171103},
        pages = {171103},
          doi = {10.1103/PhysRevLett.109.171103},
archivePrefix = {arXiv},
       eprint = {1208.3947},
 primaryClass = {astro-ph.SR},
       adsurl = {https://ui.adsabs.harvard.edu/abs/2012PhRvL.109q1103C}
}

@ARTICLE{karak_2023,
       author = {{Karak}, Bidya Binay},
        title = "{Models for the long-term variations of solar activity}",
      journal = {Living Reviews in Solar Physics},
         year = 2023,
        month = dec,
       volume = {20},
       number = {1},
          eid = {3},
        pages = {3},
          doi = {10.1007/s41116-023-00037-y},
archivePrefix = {arXiv},
       eprint = {2305.17188},
 primaryClass = {astro-ph.SR},
       adsurl = {https://ui.adsabs.harvard.edu/abs/2023LRSP...20....3K}
}

@ARTICLE{schecter_2001,
       author = {{Schecter}, D.~A. and {Boyd}, J.~F. and {Gilman}, P.~A.},
        title = "{``Shallow-Water'' Magnetohydrodynamic Waves in the Solar Tachocline}",
      journal = {\apjl},
         year = 2001,
        month = apr,
       volume = {551},
       number = {2},
        pages = {L185-L188},
          doi = {10.1086/320027},
       adsurl = {https://ui.adsabs.harvard.edu/abs/2001ApJ...551L.185S}
}

@ARTICLE{lean_1990,
       author = {{Lean}, Judith},
        title = "{Evolution of the 155 Day Periodicity in Sunspot Areas during Solar Cycles 12 to 21}",
      journal = {\apj},
         year = 1990,
        month = nov,
       volume = {363},
        pages = {718},
          doi = {10.1086/169378},
       adsurl = {https://ui.adsabs.harvard.edu/abs/1990ApJ...363..718L}
}

@ARTICLE{bai_1987,
       author = {{Bai}, Taeil and {Sturrock}, Peter A.},
        title = "{The 152-day periodicity of the solar flare occurrence rate}",
      journal = {\nat},
         year = 1987,
        month = jun,
       volume = {327},
       number = {6123},
        pages = {601-604},
          doi = {10.1038/327601a0},
       adsurl = {https://ui.adsabs.harvard.edu/abs/1987Natur.327..601B}
}

@ARTICLE{hathaway_2010_review,
       author = {{Hathaway}, David H.},
        title = "{The Solar Cycle}",
      journal = {Living Reviews in Solar Physics},
         year = 2010,
        month = dec,
       volume = {7},
       number = {1},
          eid = {1},
        pages = {1},
          doi = {10.12942/lrsp-2010-1},
       adsurl = {https://ui.adsabs.harvard.edu/abs/2010LRSP....7....1H}
}

@ARTICLE{gleissberg_1939,
       author = {{Gleissberg}, W.},
        title = "{A long-periodic fluctuation of the sun-spot numbers}",
      journal = {The Observatory},
         year = 1939,
        month = jun,
       volume = {62},
        pages = {158-159},
       adsurl = {https://ui.adsabs.harvard.edu/abs/1939Obs....62..158G}
}

@ARTICLE{gurgenashvili_2016,
       author = {{Gurgenashvili}, Eka and {Zaqarashvili}, Teimuraz V. and {Kukhianidze}, Vasil and {Oliver}, Ramon and {Ballester}, Jose Luis and {Ramishvili}, Giorgi and {Shergelashvili}, Bidzina and {Hanslmeier}, Arnold and {Poedts}, Stefaan},
        title = "{Rieger-type Periodicity during Solar Cycles 14-24: Estimation of Dynamo Magnetic Field Strength in the Solar Interior}",
      journal = {\apj},
         year = 2016,
        month = jul,
       volume = {826},
       number = {1},
          eid = {55},
        pages = {55},
          doi = {10.3847/0004-637X/826/1/55},
archivePrefix = {arXiv},
       eprint = {1605.04162},
 primaryClass = {astro-ph.SR},
       adsurl = {https://ui.adsabs.harvard.edu/abs/2016ApJ...826...55G}
}

@ARTICLE{oliver_1998,
       author = {{Oliver}, R. and {Ballester}, J.~L. and {Baudin}, F.},
        title = "{Emergence of magnetic flux on the Sun as the cause of a 158-day periodicity in sunspot areas}",
      journal = {\nat},
         year = 1998,
        month = aug,
       volume = {394},
       number = {6693},
        pages = {552-553},
          doi = {10.1038/29012},
       adsurl = {https://ui.adsabs.harvard.edu/abs/1998Natur.394..552O}
}

@ARTICLE{rieger_1984,
       author = {{Rieger}, E. and {Share}, G.~H. and {Forrest}, D.~J. and {Kanbach}, G. and {Reppin}, C. and {Chupp}, E.~L.},
        title = "{A 154-day periodicity in the occurrence of hard solar flares?}",
      journal = {\nat},
         year = 1984,
        month = dec,
       volume = {312},
       number = {5995},
        pages = {623-625},
          doi = {10.1038/312623a0},
       adsurl = {https://ui.adsabs.harvard.edu/abs/1984Natur.312..623R}
}

@ARTICLE{gustavo_2026_polar,
       author = {{Souza-Gomes}, M.~D. and {Finotti}, C.~S. and {Guerrero}, G. and {Triana}, S.~A. and {Dikpati}, M. and {Smolarkiewicz}, P.~K. and {Botelho}, E.~S.},
        title = "{Simulations of the Onset and Dynamical Evolution of Inertial Waves in Solar/Stellar Interior}",
      journal = {\apj},
         year = 2026,
        month = apr,
       volume = {1001},
       number = {2},
          eid = {187},
        pages = {187},
          doi = {10.3847/1538-4357/ae579c},
archivePrefix = {arXiv},
       eprint = {2511.05724},
 primaryClass = {astro-ph.SR},
       adsurl = {https://ui.adsabs.harvard.edu/abs/2026ApJ..1001..187S}
}

@ARTICLE{gustavo_2026_MR,
       author = {{Finotti}, Conrado S. and {Guerrero}, Gustavo and {Triana}, Santiago A. and {Dikpati}, Mausumi and {Smolarkiewicz}, Piotr K.},
        title = "{Effects of Magnetic Fields on Solar Inertial Modes in Global Nonlinear Simulations}",
      journal = {arXiv e-prints},
         year = 2026,
        month = oct,
          eid = {arXiv:2610.09160},
        pages = {arXiv:2610.09160},
          doi = {10.48550/arXiv.2610.09160},
archivePrefix = {arXiv},
       eprint = {2610.09160},
 primaryClass = {astro-ph.SR},
       adsurl = {https://ui.adsabs.harvard.edu/abs/2026arXiv261009160F}
}

@ARTICLE{lekshmi_26,
       author = {{Lekshmi}, B. and {Liang}, Zhi-Chao and {Gizon}, Laurent and {Philidet}, Jordan and {Jain}, Kiran},
        title = "{Temporal variations of solar inertial mode parameters from GONG (2002-2024) and HMI (2010-2024): Rossby modes (3 <= m <= 16) and m = 1 high-latitude mode}",
      journal = {\aap},
         year = 2026,
        month = aug,
       volume = {712},
          eid = {A231},
        pages = {A231},
          doi = {10.1051/0004-6361/202659188},
archivePrefix = {arXiv},
       eprint = {2602.03741},
 primaryClass = {astro-ph.SR},
       adsurl = {https://ui.adsabs.harvard.edu/abs/2026A&A...712A.231L}
}

@ARTICLE{gilman_2000,
       author = {{Gilman}, Peter A.},
        title = "{Magnetohydrodynamic ``Shallow Water'' Equations for the Solar Tachocline}",
      journal = {\apjl},
         year = 2000,
        month = nov,
       volume = {544},
       number = {1},
        pages = {L79-L82},
          doi = {10.1086/317291},
       adsurl = {https://ui.adsabs.harvard.edu/abs/2000ApJ...544L..79G}
}

@ARTICLE{dikpati_2020_MR,
       author = {{Dikpati}, Mausumi and {Gilman}, Peter A. and {Chatterjee}, Subhamoy and {McIntosh}, Scott W. and {Zaqarashvili}, Teimuraz V.},
        title = "{Physics of Magnetohydrodynamic Rossby Waves in the Sun}",
      journal = {\apj},
         year = 2020,
        month = jun,
       volume = {896},
       number = {2},
          eid = {141},
        pages = {141},
          doi = {10.3847/1538-4357/ab8b63},
       adsurl = {https://ui.adsabs.harvard.edu/abs/2020ApJ...896..141D}
}

@ARTICLE{zaqa07,
       author = {{Zaqarashvili}, T.~V. and {Oliver}, R. and {Ballester}, J.~L. and {Shergelashvili}, B.~M.},
        title = "{Rossby waves in ``shallow water'' magnetohydrodynamics}",
      journal = {\aap},
         year = 2007,
        month = aug,
       volume = {470},
       number = {3},
        pages = {815-820},
          doi = {10.1051/0004-6361:20077382},
archivePrefix = {arXiv},
       eprint = {astro-ph/0703105},
 primaryClass = {astro-ph},
       adsurl = {https://ui.adsabs.harvard.edu/abs/2007A&A...470..815Z}
}

@ARTICLE{mandal26,
       author = {{Mandal}, Krishnendu and {Kosovichev}, Alexander G.},
        title = "{Helioseismic evidence that the solar dynamo originates near the tachocline}",
      journal = {Scientific Reports},
         year = 2026,
        month = jan,
       volume = {16},
       number = {1},
          eid = {4222},
        pages = {4222},
          doi = {10.1038/s41598-025-34336-1},
       adsurl = {https://ui.adsabs.harvard.edu/abs/2026NatSR..16.4222M}
}

@ARTICLE{trelles_2021,
       author = {{Trelles Arjona}, J.~C. and {Mart{\'\i}nez Gonz{\'a}lez}, M.~J. and {Ruiz Cobo}, B.},
        title = "{Mapping the Hidden Magnetic Field of the Quiet Sun}",
      journal = {\apjl},
         year = 2021,
        month = jul,
       volume = {915},
       number = {1},
          eid = {L20},
        pages = {L20},
          doi = {10.3847/2041-8213/ac0af2},
archivePrefix = {arXiv},
       eprint = {2106.10546},
 primaryClass = {astro-ph.SR},
       adsurl = {https://ui.adsabs.harvard.edu/abs/2021ApJ...915L..20T}
}

@ARTICLE{jcd_1996_modelS,
       author = {{Christensen-Dalsgaard}, J. and {Dappen}, W. and {Ajukov}, S.~V. and {Anderson}, E.~R. and {Antia}, H.~M. and {Basu}, S. and {Baturin}, V.~A. and {Berthomieu}, G. and {Chaboyer}, B. and {Chitre}, S.~M. and {Cox}, A.~N. and {Demarque}, P. and {Donatowicz}, J. and {Dziembowski}, W.~A. and {Gabriel}, M. and {Gough}, D.~O. and {Guenther}, D.~B. and {Guzik}, J.~A. and {Harvey}, J.~W. and {Hill}, F. and {Houdek}, G. and {Iglesias}, C.~A. and {Kosovichev}, A.~G. and {Leibacher}, J.~W. and {Morel}, P. and {Proffitt}, C.~R. and {Provost}, J. and {Reiter}, J. and {Rhodes}, Jr., E.~J. and {Rogers}, F.~J. and {Roxburgh}, I.~W. and {Thompson}, M.~J. and {Ulrich}, R.~K.},
        title = "{The Current State of Solar Modeling}",
      journal = {Science},
         year = 1996,
        month = may,
       volume = {272},
       number = {5266},
        pages = {1286-1292},
          doi = {10.1126/science.272.5266.1286},
       adsurl = {https://ui.adsabs.harvard.edu/abs/1996Sci...272.1286C}
}

@ARTICLE{zhao_26_MR,
       author = {{Zhao}, Junwei and {Chen}, Ruizhu and {Norton}, Aimee A.},
        title = "{Long-term Clustering Pattern of Solar Active Regions and Their Potential Connection with Magneto-Rossby Waves}",
      journal = {\apj},
         year = 2026,
        month = jun,
       volume = {1004},
       number = {2},
          eid = {175},
        pages = {175},
          doi = {10.3847/1538-4357/ae734d},
archivePrefix = {arXiv},
       eprint = {2605.25501},
 primaryClass = {astro-ph.SR},
       adsurl = {https://ui.adsabs.harvard.edu/abs/2026ApJ..1004..175Z}
}

@ARTICLE{mandal24_DW,
       author = {{Mandal}, Krishnendu and {Kosovichev}, Alexander G. and {Pipin}, Valery V.},
        title = "{Helioseismic Properties of Dynamo Waves in the Variation of Solar Differential Rotation}",
      journal = {arXiv e-prints},
         year = 2024,
        month = feb,
          eid = {arXiv:2402.15647},
        pages = {arXiv:2402.15647},
          doi = {10.48550/arXiv.2402.15647},
archivePrefix = {arXiv},
       eprint = {2402.15647},
 primaryClass = {astro-ph.SR},
       adsurl = {https://ui.adsabs.harvard.edu/abs/2024arXiv240215647M}
}

@ARTICLE{mandal24_IW,
       author = {{Mandal}, Krishnendu and {Hanasoge}, Shravan M.},
        title = "{Probing Depth Variations of Solar Inertial Modes through Normal Mode Coupling}",
      journal = {\apj},
         year = 2024,
        month = may,
       volume = {967},
       number = {1},
          eid = {46},
        pages = {46},
          doi = {10.3847/1538-4357/ad391b},
archivePrefix = {arXiv},
       eprint = {2403.08150},
 primaryClass = {astro-ph.SR},
       adsurl = {https://ui.adsabs.harvard.edu/abs/2024ApJ...967...46M}
}

@ARTICLE{blume23,
       author = {{Blume}, Catherine C. and {Hindman}, Bradley W. and {Matilsky}, Loren I.},
        title = "{Inertial Waves in a Nonlinear Simulation of the Sun's Convection Zone and Radiative Interior}",
      journal = {arXiv e-prints},
         year = 2023,
        month = dec,
          eid = {arXiv:2312.14270},
        pages = {arXiv:2312.14270},
          doi = {10.48550/arXiv.2312.14270},
archivePrefix = {arXiv},
       eprint = {2312.14270},
 primaryClass = {astro-ph.SR},
       adsurl = {https://ui.adsabs.harvard.edu/abs/2023arXiv231214270B}
}

@ARTICLE{mandal21,
       author = {{Mandal}, K. and {Hanasoge}, S.~M. and {Gizon}, L.},
        title = "{Detection of Rossby modes with even azimuthal orders using helioseismic normal-mode coupling}",
      journal = {\aap},
         year = 2021,
        month = aug,
       volume = {652},
          eid = {A96},
        pages = {A96},
          doi = {10.1051/0004-6361/202141044},
archivePrefix = {arXiv},
       eprint = {2106.03971},
 primaryClass = {astro-ph.SR},
       adsurl = {https://ui.adsabs.harvard.edu/abs/2021A&A...652A..96M}
}

@ARTICLE{jishnu22,
       author = {{Bhattacharya}, Jishnu and {Hanasoge}, Shravan M.},
        title = "{A spectral solver for solar inertial waves}",
      journal = {arXiv e-prints},
         year = 2022,
        month = nov,
          eid = {arXiv:2211.03323},
        pages = {arXiv:2211.03323},
archivePrefix = {arXiv},
       eprint = {2211.03323},
 primaryClass = {astro-ph.SR},
       adsurl = {https://ui.adsabs.harvard.edu/abs/2022arXiv221103323B}
}

@ARTICLE{larson18,
       author = {{Larson}, Timothy P. and {Schou}, Jesper},
        title = "{Global-Mode Analysis of Full-Disk Data from the Michelson Doppler Imager and the Helioseismic and Magnetic Imager}",
      journal = {\solphys},
         year = 2018,
        month = feb,
       volume = {293},
       number = {2},
          eid = {29},
        pages = {29},
          doi = {10.1007/s11207-017-1201-5},
       adsurl = {https://ui.adsabs.harvard.edu/abs/2018SoPh..293...29L}
}

@ARTICLE{bekki22_linear,
       author = {{Bekki}, Yuto and {Cameron}, Robert H. and {Gizon}, Laurent},
        title = "{Theory of solar oscillations in the inertial frequency range: Linear modes of the convection zone}",
      journal = {\aap},
         year = 2022,
        month = jun,
       volume = {662},
          eid = {A16},
        pages = {A16},
          doi = {10.1051/0004-6361/202243164},
archivePrefix = {arXiv},
       eprint = {2203.04442},
 primaryClass = {astro-ph.SR},
       adsurl = {https://ui.adsabs.harvard.edu/abs/2022A&A...662A..16B}
}

@ARTICLE{waidele23,
       author = {{Waidele}, M. and {Zhao}, Junwei},
        title = "{Observed Power and Frequency Variations of Solar Rossby Waves with Solar Cycles}",
      journal = {\apjl},
         year = 2023,
        month = sep,
       volume = {954},
       number = {1},
          eid = {L26},
        pages = {L26},
          doi = {10.3847/2041-8213/acefd0},
archivePrefix = {arXiv},
       eprint = {2308.07040},
 primaryClass = {astro-ph.SR},
       adsurl = {https://ui.adsabs.harvard.edu/abs/2023ApJ...954L..26W}
}

@ARTICLE{jain_2024,
       author = {{Jain}, Rekha and {Hindman}, Bradley W. and {Blume}, Catherine},
        title = "{A Unifying Model of Mixed Inertial Modes in the Sun}",
      journal = {\apjl},
         year = 2024,
        month = apr,
       volume = {965},
       number = {1},
          eid = {L8},
        pages = {L8},
          doi = {10.3847/2041-8213/ad35c6},
       adsurl = {https://ui.adsabs.harvard.edu/abs/2024ApJ...965L...8J}
}

@ARTICLE{hanasoge_2026,
       author = {{Hanasoge}, Shravan M.},
        title = "{Discovery of Thermal Rossby Waves and Evidence for Weak Large-scale Convection in the Solar Interior}",
      journal = {\apjl},
         year = 2026,
        month = jan,
       volume = {997},
       number = {1},
          eid = {L22},
        pages = {L22},
          doi = {10.3847/2041-8213/ae3186},
       adsurl = {https://ui.adsabs.harvard.edu/abs/2026ApJ...997L..22H}
}

@ARTICLE{hindman_23,
       author = {{Hindman}, Bradley W. and {Jain}, Rekha},
        title = "{Overstable Convective Modes in a Polytropic Stellar Atmosphere}",
      journal = {\apj},
         year = 2023,
        month = feb,
       volume = {943},
       number = {2},
          eid = {127},
        pages = {127},
          doi = {10.3847/1538-4357/acaec4},
archivePrefix = {arXiv},
       eprint = {2305.07064},
 primaryClass = {astro-ph.SR},
       adsurl = {https://ui.adsabs.harvard.edu/abs/2023ApJ...943..127H}
}

@ARTICLE{mandal19,
       author = {{Hanasoge}, Shravan and {Mandal}, Krishnendu},
        title = "{Detection of Rossby Waves in the Sun using Normal-mode Coupling}",
      journal = {\apjl},
         year = 2019,
        month = feb,
       volume = {871},
       number = {2},
          eid = {L32},
        pages = {L32},
          doi = {10.3847/2041-8213/aaff60},
       adsurl = {https://ui.adsabs.harvard.edu/abs/2019ApJ...871L..32H}
}

@ARTICLE{mandal2020,
       author = {{Mandal}, Krishnendu and {Hanasoge}, Shravan},
        title = "{Properties of Solar Rossby Waves from Normal Mode Coupling and Characterizing Its Systematics}",
      journal = {\apj},
         year = 2020,
        month = mar,
       volume = {891},
       number = {2},
          eid = {125},
        pages = {125},
          doi = {10.3847/1538-4357/ab7227},
archivePrefix = {arXiv},
       eprint = {1908.05890},
 primaryClass = {astro-ph.SR},
       adsurl = {https://ui.adsabs.harvard.edu/abs/2020ApJ...891..125M}
}

@article{gizon18,
	Adsurl = {http://adsabs.harvard.edu/abs/2018NatAs.tmp...54L},
	Archiveprefix = {arXiv},
	Author = {{L{\"o}ptien}, B. and {Gizon}, L. and {Birch}, A.~C. and {Schou}, J. and {Proxauf}, B. and {Duvall}, T.~L. and {Bogart}, R.~S. and {Christensen}, U.~R.},
	Doi = {10.1038/s41550-018-0460-x},
	Eprint = {1805.07244},
	Journal = {Nature Astronomy},
	Month = may,
	Primaryclass = {astro-ph.SR},
	Title = {{Global-scale equatorial Rossby waves as an essential component of solar internal dynamics}},
	Year = 2018}

@ARTICLE{saio_82,
   author = {{Saio}, H.},
    title = "{R-mode oscillations in uniformly rotating stars}",
  journal = {\apj},
     year = 1982,
    month = may,
   volume = 256,
    pages = {717-735},
      doi = {10.1086/159945},
   adsurl = {http://adsabs.harvard.edu/abs/1982ApJ...256..717S}
}

@ARTICLE{provost_81,
   author = {{Provost}, J. and {Berthomieu}, G. and {Rocca}, A.},
    title = "{Low Frequency Oscillations of a Slowly Rotating Star - Quasi Toroidal Modes}",
  journal = {\aap},
     year = 1981,
    month = jan,
   volume = 94,
    pages = {126},
   adsurl = {http://adsabs.harvard.edu/abs/1981A%26A....94..126P}
}

@article{hanasoge18,
	Author = {{Hanasoge}, S.},
	Journal = {\apj},
	Month = jul,
	Pages = {46},
	Title = {{Measurement Process and Inversions Using Helioseismic Normal-mode Coupling}},
	Volume = 861,
	Eprint = {1802.02776},
	Year = 2018}

@article{hanasoge17_etal,
	Adsurl = {http://adsabs.harvard.edu/abs/2017MNRAS.470.1404H},
	Archiveprefix = {arXiv},
	Author = {{Hanasoge}, S.~M. and {Woodard}, M. and {Antia}, H.~M. and {Gizon}, L. and {Sreenivasan}, K.~R.},
	Doi = {10.1093/mnras/stx1298},
	Eprint = {1705.08204},
	Journal = {\mnras},
	Month = sep,
	Pages = {1404-1420},
	Primaryclass = {astro-ph.SR},
	Title = {{Sensitivity of helioseismic measurements of normal-mode coupling to flows and sound-speed perturbations}},
	Volume = 470,
	Year = 2017}

@article{woodard16,
	Adsurl = {http://adsabs.harvard.edu/abs/2016MNRAS.460.3292W},
	Archiveprefix = {arXiv},
	Author = {{Woodard}, M.~F.},
	Doi = {10.1093/mnras/stw1223},
	Eprint = {1605.06192},
	Journal = {\mnras},
	Month = aug,
	Pages = {3292-3297},
	Primaryclass = {astro-ph.SR},
	Title = {{Evidence for large-scale subsurface convection in the Sun}},
	Volume = 460,
	Year = 2016}

@ARTICLE{dikpati2018,
       author = {{Dikpati}, Mausumi and {Belucz}, Bernadett and {Gilman}, Peter A. and
         {McIntosh}, Scott W.},
        title = "{Phase Speed of Magnetized Rossby Waves that Cause Solar Seasons}",
      journal = {\apj},
         year = "2018",
        month = "Aug",
       volume = {862},
       number = {2},
          eid = {159},
        pages = {159},
          doi = {10.3847/1538-4357/aacefa},
       adsurl = {https://ui.adsabs.harvard.edu/abs/2018ApJ...862..159D}
}

@ARTICLE{zaqa_QBO_2010,
       author = {{Zaqarashvili}, Teimuraz V. and {Carbonell}, Marc and
         {Oliver}, Ram{\'o}n and {Ballester}, Jos{\'e} Luis},
        title = "{Quasi-biennial Oscillations in the Solar Tachocline Caused by Magnetic Rossby Wave Instabilities}",
      journal = {\apjl},
         year = "2010",
        month = "Nov",
       volume = {724},
       number = {1},
        pages = {L95-L98},
          doi = {10.1088/2041-8205/724/1/L95},
archivePrefix = {arXiv},
       eprint = {1011.1361},
 primaryClass = {astro-ph.SR},
       adsurl = {https://ui.adsabs.harvard.edu/abs/2010ApJ...724L..95Z}
}

@ARTICLE{zaqa_mag_rossby2010,
       author = {{Zaqarashvili}, Teimuraz V. and {Carbonell}, Marc and
         {Oliver}, Ram{\'o}n and {Ballester}, Jos{\'e} Luis},
        title = "{Magnetic Rossby Waves in the Solar Tachocline and Rieger-Type Periodicities}",
      journal = {\apj},
         year = "2010",
        month = "Feb",
       volume = {709},
       number = {2},
        pages = {749-758},
          doi = {10.1088/0004-637X/709/2/749},
archivePrefix = {arXiv},
       eprint = {0911.4591},
 primaryClass = {astro-ph.SR},
       adsurl = {https://ui.adsabs.harvard.edu/abs/2010ApJ...709..749Z}
}

@ARTICLE{larson2015,
       author = {{Larson}, Timothy P. and {Schou}, Jesper},
        title = "{Improved Helioseismic Analysis of Medium-{\ensuremath{\ell}} Data from the Michelson Doppler Imager}",
      journal = {\solphys},
         year = 2015,
        month = nov,
       volume = {290},
       number = {11},
        pages = {3221-3256},
          doi = {10.1007/s11207-015-0792-y},
archivePrefix = {arXiv},
       eprint = {1511.05217},
 primaryClass = {astro-ph.SR},
       adsurl = {https://ui.adsabs.harvard.edu/abs/2015SoPh..290.3221L}
}
\bibliographystyle{aasjournalv7}

\end{document}